\documentclass[aps,prl,reprint,superscriptaddress]{revtex4-2}
\usepackage{blindtext}
\usepackage{xcolor}
\usepackage{hyperref}
\usepackage{epsfig}
\usepackage{subfigure}
\usepackage{graphicx}
\usepackage[toc,page]{appendix}
\usepackage{epstopdf}
\usepackage{amsmath,amssymb,amsfonts}
\usepackage{array}
\usepackage{url}
\usepackage{hyperref}
\usepackage{lineno}
\usepackage{xspace}
\usepackage{listings}
\usepackage{float}
\usepackage{subfigure}
\usepackage{subfiles}
\usepackage{placeins}

\begin{document}
\title{Sensitivity of transverse-momentum-differential radial-flow fluctuations to partonic scattering dynamics}

\author{Bappaditya Mondal}
\email{bappaditya@niser.ac.in}
\affiliation{School of Physical Sciences, National Institute of Science Education and Research, Jatni 752050, Odisha, India}
\affiliation{Homi Bhabha National Institute, Training School Complex, Anushaktinagar, Mumbai 400094, Maharashtra, India}

\author{Bedangadas Mohanty}
\email{bedanga@niser.ac.in}
\affiliation{School of Physical Sciences, National Institute of Science Education and Research, Jatni 752050, Odisha, India}
\affiliation{Homi Bhabha National Institute, Training School Complex, Anushaktinagar, Mumbai 400094, Maharashtra, India}
\affiliation{Institute of Physics, Sachivalaya Marg, Sainik School Post, Bhubaneswar 751005, Odisha, India}

\date{\today}

  \begin{abstract}

Recent measurements at the LHC and RHIC have highlighted a new observable, $v_{0}(p_{\mathrm{T}})$, which probes event-by-event fluctuations of radial flow differentially in $p_T$. We investigate the sensitivity of $v_{0}(p_{\mathrm{T}})$ to partonic scattering dynamics in Au+Au collisions at $\sqrt{s_{\mathrm{NN}}}=200$ GeV using the string-melting version of A Multi-Phase Transport (AMPT) model. We find that, in the 0--40\% centrality interval, partonic scattering substantially modifies the final-state $v_0(p_{\rm T})$, whereas the hadronic cascade has a comparatively small effect within the AMPT framework. Increasing the in-medium nominal partonic scattering cross section ($\sigma_p$) from 3 to 15 mb enhances $v_0(p_{\rm T})$ and brings the calculations closer to STAR measurements in 0–40\% centrality, although substantial discrepancies remain in peripheral collisions. More importantly, two partonic scattering configurations with the same nominal total cross section of $\sigma_{\mathrm{p}}=15$ mb, but different angular distributions of parton–parton scatterings, produce very similar average $p_T$ spectra while exhibiting markedly different $v_0(p_{\mathrm{T}})$ responses. The configuration with less forward-peaked scattering, which also has a larger momentum transport cross section at fixed parton-pair energy, produces the stronger differential response. These results demonstrate that the nominal total partonic scattering cross section ($\sigma_p$) alone does not fully characterize the $v_0(p_{\mathrm{T}})$ response in AMPT and suggest that differential radial-flow fluctuations provide complementary sensitivity to the microscopic partonic scattering dynamics.

\end{abstract}

\maketitle

\section{Introduction}

Relativistic heavy-ion collisions at the Large Hadron Collider (LHC) and the Relativistic Heavy Ion Collider (RHIC) create strongly interacting matter at extreme temperatures and energy densities, where Quantum Chromodynamics (QCD) predicts the formation of a deconfined quark--gluon plasma (QGP)~\cite{STAR:2005gfr,PHENIX:2004vcz,BRAHMS:2004adc,PHOBOS:2004zne,Shuryak:1978ij,Cleymans:1985wb,ALICE:2014sbx}. The large pressure gradients generated in the early stages of the collision drive the collective expansion of the medium as it evolves through the partonic and hadronic phases before freeze-out~\cite{Ollitrault:2007du}. This collective expansion is imprinted on the transverse momentum ($p_T$) distributions of the final-state particles, making collective flow observables powerful probes of the transport properties, equation of state, and microscopic dynamics of the created medium.

The collective expansion of the medium can be separated into anisotropic and isotropic components. Measurements of anisotropic flow have extensively constrained the azimuthally dependent response to the initial geometry~\cite{Voloshin:1994mz,Poskanzer:1998yz,Teaney:2000cw,Qin:2010pf}. The $p_T$ dependence of fluctuations in the azimuthally averaged particle spectrum provides a complementary view of the same evolving system. Unlike anisotropic flow, which is routinely investigated as a function of $p_T$, radial flow has traditionally been characterized by the average transverse expansion velocity, $\langle\beta\rangle$, extracted from Blast-Wave fits to particle spectra~\cite{Schnedermann:1993ws,STAR:2017sal,ALICE:2019hno}. While the Blast-Wave approach successfully quantifies the average radial expansion, it provides only a single value over the fitted $p_T$ range, obscuring its $p_T$ dependence. A $p_T$-differential characterization of radial flow is therefore essential for exploring momentum-dependent features, such as mass ordering, analogous to those observed in anisotropic flow.

Motivated by this need, a $p_T$-differential radial flow observable, $v_{0}(p_T)$, was recently proposed to characterize event-by-event fluctuations of radial expansion~\cite{Schenke:2020uqq,Parida:2024ckk}.  This observable characterizes how fluctuations of particle production at a given $p_{\rm T}$ correlate with event-wise mean-$p_{\rm T}$ fluctuations. Its connection to radial expansion makes it useful for studying radial-flow fluctuations, although $v_0(p_{\rm T})$ is a correlation observable, not a direct measurement of the radial velocity. Measurements by the ALICE and ATLAS Collaborations in Pb+Pb collisions at $\sqrt{s_{\rm NN}}=5.02$ TeV have shown that $v_{0}(p_T)$ is sensitive to the QCD equation of state and bulk viscosity, highlighting its potential as a probe of the medium's collective dynamics~\cite{ALICE:2025iud,ATLAS:2025ztg}.

The final-state $v_0(p_{\mathrm{T}})$ reflects not only the collective expansion of the medium but also the underlying collision dynamics that shape the particle momentum distributions. Recent theoretical studies have demonstrated its sensitivity to the initial conditions, the medium response, and subsequent hadronic evolution~\cite{Du:2025dpu,Saha:2025nyu,Jia:2025rab}. In particular, AMPT calculations for Pb+Pb collisions at $\sqrt{s_{\mathrm{NN}}}=5.02$ TeV show that partonic scatterings strongly enhance $v_0(p_{\mathrm{T}})$ and that quark coalescence can account for its baryon--meson splitting~\cite{Wan:2025rzg}. How this response depends on the microscopic structure of the partonic scatterings, however, remains to be established. The present study addresses this question by investigating the sensitivity of $v_0(p_{\mathrm{T}})$ to the scattering angular distribution at a fixed nominal total partonic cross section.

The microscopic dynamics of partonic interactions are commonly characterized in transport models by their total scattering cross section ($\sigma_p$ or $\sigma_{tot}$, used interchangeably throughout this manuscript). However, the total cross section specifies the overall scattering probability without uniquely determining the angular distribution of momentum transfer. Scattering configurations with identical total cross sections may therefore differ in their effectiveness in redistributing momentum and generating collective motion. While the influence of partonic scattering dynamics on anisotropic flow has been extensively investigated, it is important to examine whether $p_{T}$-differential radial-flow fluctuations provide sensitivity to these microscopic differences.

Here, we investigate this question using the string-melting version of AMPT for Au+Au collisions at $\sqrt{s_{\rm NN}}=200$ GeV. We first examine the response of $v_0(p_T)$ to partonic and hadronic rescattering and to variations in the total partonic cross section $\sigma_p$, comparing the calculations with STAR measurements~\cite{Wang:2026tvi,WangSQM2026, MondalDAE2026}. We then compare two partonic scattering configurations with identical nominal total cross sections but different angular distributions. By examining both the average transverse-momentum spectra and their event-by-event fluctuations, we investigate whether $v_0(p_T)$ reveals differences in partonic scattering dynamics that are not apparent in the average particle spectra.

\section{Transport model and analysis}
\label{AMPT}

\subsection{Model description}

The AMPT model is a hybrid transport framework widely used to simulate the space-time evolution of relativistic heavy-ion collisions over a broad range of collision energies~\cite{Lin:2001zk,Lin:2004en}. It describes the collision evolution through four successive stages: (i) initial particle production, (ii) partonic scatterings, (iii) hadronization, and (iv) hadronic rescattering. The initial conditions are provided by the Heavy Ion Jet Interaction Generator (HIJING), where hard scatterings produce minijet partons while soft interactions generate excited strings~\cite{Gyulassy:1994ew}. The Lund string fragmentation parameters are set to $a_L=0.55$ and $b_L=0.15~\mathrm{GeV}^{-2}$ throughout this study. In this work, we use the string-melting version of AMPT (AMPT-SM)~\cite{Greco:2003xt,Fries:2003vb,Fries:2003kq}. This treatment allows for an extended partonic evolution before the system enters the hadronic phase. In the hadronic phase, the produced hadrons can undergo further interactions before kinetic freeze-out. The duration of this hadronic evolution (described by A Relativistic Transport (ART) model) is controlled by the hadronic cascade time in AMPT, which determines how long hadronic rescatterings are allowed to continue. Unless otherwise stated, we use a hadronic cascade time of 30 fm/$c$, allowing hadronic interactions to continue for a longer period. To suppress hadronic interaction and study its effect on $v_0(p_T)$, we reduce the cascade time to 0.6 fm/$c$.

After discussing the hadronic phase time, we now discuss the partonic stage of the collision. In AMPT-SM, deconfined quarks and antiquarks undergo elastic scatterings described by the ZPC. The strength of these interactions is governed by the partonic total cross section, $\sigma_p$ (also denoted as $\sigma_{\rm tot}$), which is determined by the screened differential cross section~\cite{MacKay:2022uxo}:

\begin{equation}
\frac{d\sigma}{d\hat{t}}=\frac{9\pi\alpha_s^2}{2}\frac{1+\mu^2/\hat{s}}{(\hat{t}-\mu^2)^2},
\end{equation}

where $\alpha_s$ is the effective strong coupling constant, $\mu$ is the Debye screening mass, and $\hat{s}$ and $\hat{t}$ are the Mandelstam variables. The corresponding total cross section is

\begin{equation}
\sigma_{\rm tot}=\frac{9\pi\alpha_s^2}{2\mu^2}.
\end{equation}

The total cross section determines the overall strength of partonic interactions. However, it does not fully characterize the scattering process, since the angular distribution also plays an important role. In ZPC, this distribution is controlled by the parameter $a=\mu^2/\hat{s}$. The normalized angular distribution in the parton-pair center-of-mass frame is given by

\begin{equation}
\frac{1}{\sigma_{\text{tot}}}\frac{d\sigma}{d\cos\theta_{\rm cm}}=
\frac{2a(1+a)}{[1-\cos\theta_{\rm cm}+2a]^2},
\label{eq}
\end{equation}

where $\theta_{\rm cm}$ is the scattering angle. Smaller values of $a$ correspond to more forward-peaked scatterings, whereas larger values lead to a broader angular distribution.

To quantify the angular redistribution during partonic scatterings, we consider the transport cross section weighted by $\sin^2\theta_{\rm cm}$, defined as $\sigma_{\rm tr}=\int d\sigma\,\sin^2\theta_{\rm cm}$. Its ratio to the total cross section is

\begin{equation}
\frac{\sigma_{\rm tr}}{\sigma_{\rm tot}}=
4a(1+a)\left[(1+2a)\ln(1+1/a)-2\right].
\end{equation}

This ratio approaches $2/3$ for isotropic scattering and decreases for increasingly forward-peaked distributions. Since the total cross section depends on both $\alpha_s$ and $\mu$, different combinations of these parameters can yield the same $\sigma_{\rm tot}$. However, changing $\mu$ while adjusting $\alpha_s$ to keep $\sigma_{\rm tot}$ fixed leads to a different value of $a=\mu^2/\hat{s}$ and hence a different angular distribution. Thus, configurations with the same total cross section can exhibit different angular distributions and transport cross sections.

With this distinction in mind, we investigate the sensitivity of $v_0(p_T)$ to both the strength and angular distribution of partonic interactions. First, to study the effect of the interaction strength, we vary $\alpha_s$ while keeping the screening mass fixed at $\mu=2.265$ fm$^{-1}$. The default ZPC parameters, $\alpha_s=0.330$ and $\mu=2.265$ fm$^{-1}$, give a total cross section of $\sigma_p=3$ mb. Increasing $\alpha_s$ to 0.604 and 0.740, while keeping $\mu$ unchanged, increases the total cross section to 10 and 15 mb, respectively.

Next, to investigate the effect of the scattering angular distribution independently of the total cross section, we compare two configurations with the same total cross section of $\sigma_p=15$ mb but different ZPC parameters: case I, with $\alpha_s=0.740$ and $\mu=2.265$ fm$^{-1}$, and case II, with $\alpha_s=0.330$ and $\mu=1.009$ fm$^{-1}$. Although the total cross sections are identical, the different screening masses lead to different angular distributions and values of $\sigma_{\rm tr}/\sigma_{\rm tot}$. This comparison allows us to examine the sensitivity of $v_0(p_T)$ to the angular structure of partonic interactions at a fixed total cross section.

Throughout this study, $\alpha_s$ and $\mu$ are treated as effective parameters of the ZPC scattering prescription. Their variations are intended to investigate the sensitivity of $v_0(p_T)$ to the strength and angular structure of partonic interactions, rather than to extract these parameters from data. Unless otherwise stated, all other model parameters are kept at their default values in AMPT version AMPT-v1.26t9b-v2.26t9b.

\subsection{Analysis and methodology}

In this work, we employ the $p_T$-differential radial flow observable, $v_{0}(p_T)$, introduced in Refs.~\cite{Schenke:2020uqq,Parida:2024ckk}, to quantify event-by-event fluctuations of radial expansion as a function of $p_T$. The observable is defined as

\begin{equation}
v_{0}(p_T)=
\frac{\langle \delta f(p_T)\; \delta[p_T]\rangle}
{\langle f(p_T)\rangle \; \sigma([p_T])},
\end{equation}

where $[p_T]$ denotes the event-by-event mean transverse momentum of charged particles and $\sigma([p_T])$ is its standard deviation,

\begin{equation}
\sigma([p_T])=
\sqrt{\langle [p_T]^2\rangle-\langle [p_T]\rangle^2}.
\end{equation}

Here, $\langle\cdots\rangle$ represents the average over all events, while $f(p_T)$ is the normalized transverse momentum distribution of particles, $f(p_T)=\frac{1}{N}\frac{dN}{dp_T}$, with $N$ being the total particle multiplicity in a given event. The quantities $\delta f(p_T)$ and $\delta[p_T]$ denote the event-by-event fluctuations of $f(p_T)$ and $[p_T]$ about their corresponding event-averaged values. To suppress short-range nonflow correlations and enhance the sensitivity to collective radial expansion, the observable is calculated using the sub-event method. In this approach, each event is divided into two pseudorapidity sub-events separated by an $\eta$ gap of 0.1, following the STAR experimental analysis. The transverse momentum distribution, $f(p_T)$, is evaluated in one sub-event, while the event-by-event mean transverse momentum, $[p_T]$, is determined from the other. This procedure significantly reduces contributions from short-range correlations arising from resonance decays, jets, and other nonflow sources~\cite{ALICE:2025iud,ATLAS:2025ztg}.

The physical interpretation of $v_{0}(p_{\mathrm{T}})$ is straightforward.  It measures how the particle yield at a given $p_T$ responds to event-by-event fluctuations of the mean transverse momentum. Since the event-by-event mean transverse momentum serves as a proxy for the strength of radial collective expansion, $v_{0}(p_{\mathrm{T}})$ provides a differential measure of radial flow fluctuations. In events with stronger radial expansion, the particle spectrum shifts toward higher transverse momentum, leading to a depletion of low-$p_{\mathrm{T}}$ particles and an enhancement of high-$p_{\mathrm{T}}$ particles. Consequently, $v_{0}(p_{\mathrm{T}})$ quantifies how different regions of the transverse momentum spectrum are correlated with event-by-event fluctuations of radial flow.

We analyze 20 million AMPT events for each model configuration considered in this study. The collision centrality is determined from the charged-particle multiplicity within $|\eta|<0.5$, following the same centrality definition as that used in the STAR measurements~\cite{Wang:2026tvi,WangSQM2026, MondalDAE2026}. Results are presented for central (0--40\%) and peripheral (70--80\%) Au+Au collisions. The 0--40\% result is obtained by taking the event-weighted average of the results from four centrality intervals: 0--10\%, 10--20\%, 20--30\%, and 30--40\%. Unless otherwise stated, inclusive charged hadrons are selected within $0.2<p_T<6.0$ GeV/$c$, while identified protons are analyzed within $0.4<p_T<3.6$ GeV/$c$, and kaons and pions within $0.2<p_T<3.6$ GeV/$c$. All particle species are selected within the pseudorapidity range $|\eta|<1.0$ at $\sqrt{s_{\rm NN}}=200$ GeV. These kinematic selections are chosen to be similar to those used in the STAR measurements. Statistical uncertainties are estimated using the bootstrap method.

\begin{figure*}[!htbp]
\centering
  \includegraphics[scale=0.65]{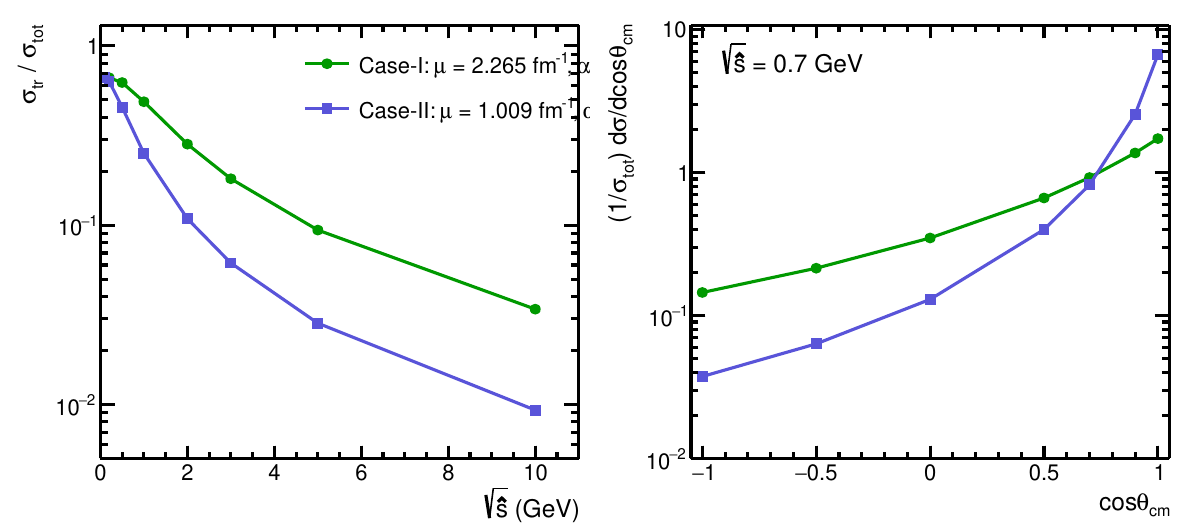}
  \caption{Left: Transport-to-total partonic cross-section ratio, $\sigma_{\rm tr}/\sigma_{\rm tot}$, as a function of the parton-pair center-of-mass energy ($\sqrt{\hat s}$) for the two ZPC parameter sets with $\sigma_{\rm tot}=15$ mb: Case I ($\alpha_s=0.740$, $\mu=2.265$ fm$^{-1}$) and Case II ($\alpha_s=0.330$, $\mu=1.009$ fm$^{-1}$). Right: Normalized parton-scattering angular distributions at $\sqrt{\hat s}=0.7$ GeV.}
  \label{fig:transport}
\end{figure*}

\begin{figure*}[!htbp]
\centering
  \includegraphics[scale=0.65]{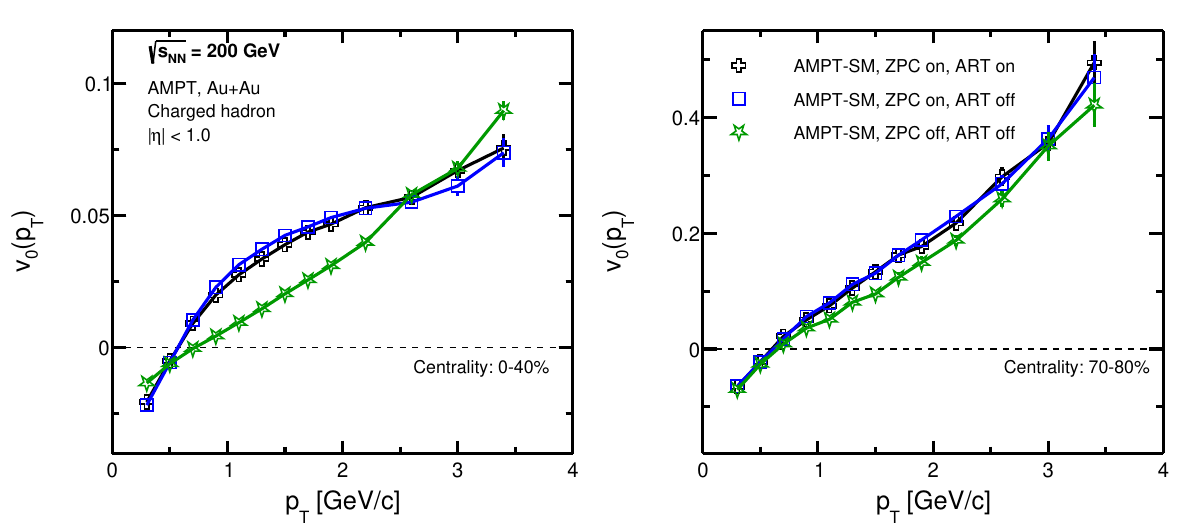}
  \caption{Charged-hadron $v_0(p_{\rm T})$ in Au+Au collisions at $\sqrt{s_{\rm NN}}=200$ GeV for 0--40\% (left) and 70--80\% (right) centrality, comparing results with both ZPC and ART enabled, ZPC enabled and ART disabled, and both ZPC and ART disabled.}
  \label{fig:stages}
\end{figure*}

\begin{figure*}[!htbp]
\centering
  \includegraphics[scale=0.65]{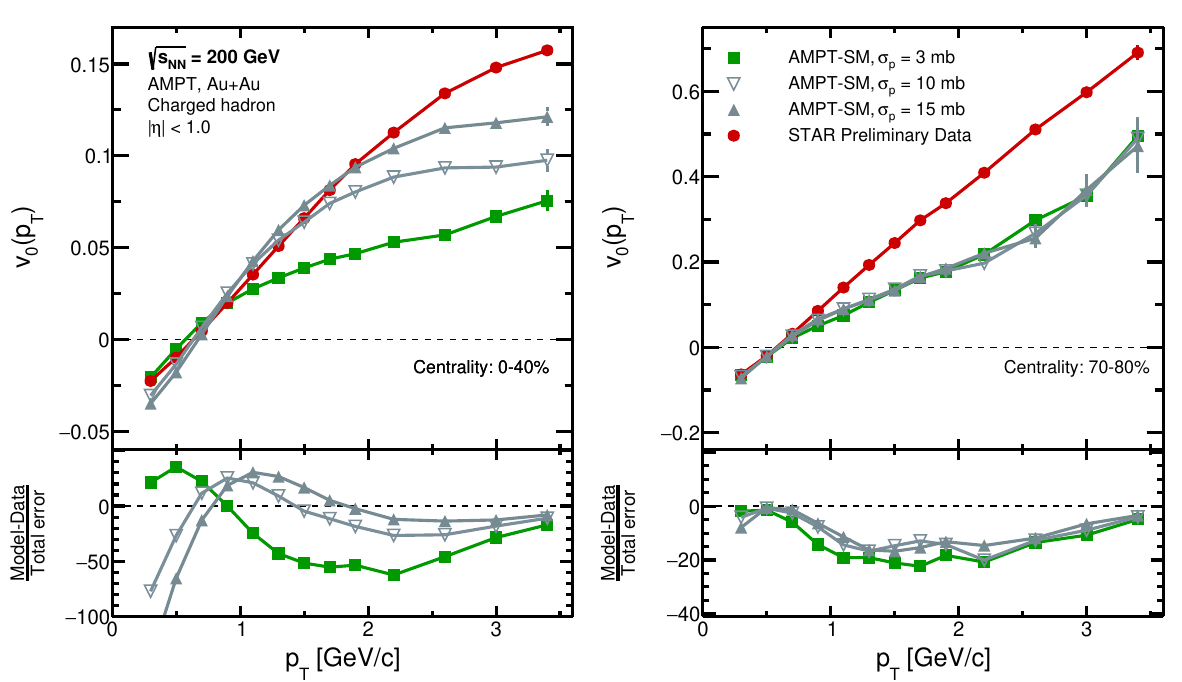}
  \caption{Upper panels: Charged-hadron $v_0(p_{\rm T})$ from AMPT-SM with nominal partonic cross sections $\sigma_p$ = 3, 10, and 15 mb compared with STAR preliminary data~\cite{MondalDAE2026} in Au+Au collisions at $\sqrt{s_{\mathrm{NN}}}=200$ GeV for 0–40\% (left) and 70–80\% (right) centrality. Lower panels: Difference between model and data (D) divided by total uncertainty.}
  \label{fig:sigmas}
\end{figure*}

\section{Results and discussion}

\subsection{Microscopic origin of the fixed-cross-section comparison}
We begin with the property of the scattering configarations that motivates the study. Figure~\ref{fig:transport} (left) displays the ratio $\sigma_{\rm tr}/\sigma_{\rm tot}$ as a function of the parton-pair center-of-mass energy $\sqrt{\hat s}$ for the two parameter sets with the same nominal total cross section of 15 mb. At a fixed energy, Case I has a larger transport-to-total cross-section ratio than Case II over the displayed energy range, as also quantified in Table~\ref{tab:transport_ratio}. The relative difference between the two cases increases with increasing $\sqrt{\hat{s}}$. Although both ratios decrease with increasing parton-pair collision energy, Case I maintains a relatively large transport efficiency, whereas Case II shows a more pronounced reduction. Both ratios become small at high $\sqrt{\hat s}$. 

\begin{table}[htbp]
\centering
\caption{Transport-to-total cross-section ratio, $\sigma_{\rm tr}/\sigma_{\rm tot}$, for Case I and Case II at selected parton-pair center-of-mass energies $\sqrt{\hat{s}}$.}
\label{tab:transport_ratio}
\begin{tabular}{ccc}
\hline
$\sqrt{\hat{s}}$ (GeV)
& Case I ($\mu=2.265~\mathrm{fm}^{-1}$)
& Case II ($\mu=1.009~\mathrm{fm}^{-1}$) \\
\hline
0.3 & 0.6575 & 0.5804 \\
0.5 & 0.6244 & 0.4552 \\
0.7 & 0.5730 & 0.3539 \\
0.9 & 0.5160 & 0.2803 \\
1.1 & 0.4611 & 0.2269 \\
\hline
\end{tabular}
\end{table}

The right panel makes the origin of this difference transparent: at the illustrative $\sqrt{\hat{s}}=0.7$ GeV, Case II is more strongly concentrated near $\cos\theta_{\rm cm}=1$, whereas Case I is comparatively less forward-peaked. Thus, two configurations (Case I and Case II) that have the same total scattering cross section (15 mb) need not have the same angular efficiency for momentum redistribution. The choice $\sqrt{\hat{s}}=0.7$ GeV is illustrative, not a measurement of the typical transport efficiency of the full collision. At a fixed parton-pair energy, Case I exhibits a less forward-peaked angular distribution and a larger transport cross section than Case II. The corresponding larger $v_0(p_{\rm T})$ observed for Case I is consistent with the different momentum-transfer characteristics of the two scattering configurations. However, the effective transport behaviour of the partonic system depends on the distribution of collision energies and the overall scattering history generated by ZPC.

\subsection{Response to partonic and hadronic rescattering}

Having established the difference between the two scattering configurations, we first ask whether partonic interactions are sufficiently important for the final-state observable to make such a distinction visible. Figure~\ref{fig:stages} compares three AMPT configurations: ZPC and ART both enabled, ZPC enabled with ART disabled, and both cascades disabled. For configurations with ZPC enabled, the partonic cross section ($\sigma_p$ or $\sigma_{\rm tot}$) is set to its default value of 3 mb, while it is set to zero when ZPC is disabled. Similarly, ART is enabled by setting the hadronic cascade time to 30 fm/$c$, whereas a cascade time of 0.6 fm/$c$ is used to suppress hadronic rescattering. In 0--40\% centrality, the two calculations with partonic scattering lie close to one another across the displayed momentum range, while the calculation without ZPC is substantially lower at intermediate $p_{\rm T}$. This indicates that, under the investigated AMPT settings, the final-state $v_0(p_{\rm T})$ exhibits greater sensitivity to partonic rescattering than to variations in the subsequent hadronic cascade. The comparison does not, however, isolate a unique stage at which the fluctuations are generated, since changing ZPC also modifies the partonic distributions entering coalescence. The right panel shows the same comparison in 70--80\% collisions. The curves are more closely grouped over much of the displayed range, suggesting a reduced sensitivity to the switches in these peripheral collisions. Together, these results indicate that $v_0(p_{\rm T})$ is more sensitive to partonic interactions than to the subsequent hadronic cascade, with a stronger sensitivity in 0–40\% than in 70–80\% centrality.

\begin{figure*}[!htbp]
\centering
  \includegraphics[scale=0.65]{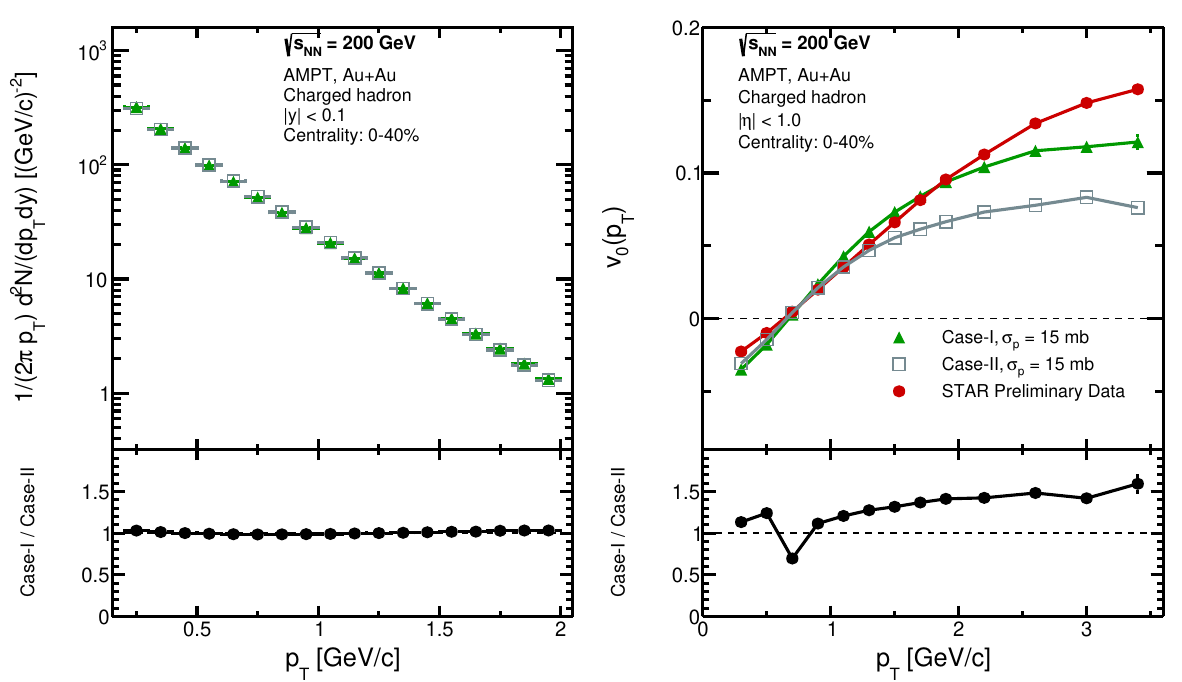}
  \caption{Upper panels: Charged-hadron $p_{\rm T}$ spectra at $|y| < 0.1$ (left) and $v_0(p_{\rm T})$ at $|\eta| < 1.0$ (right) for Case I and Case II, both with nominal total partonic cross-section $\sigma_p = 15$ mb, in 0–40\% Au+Au collisions at $\sqrt{s_{\mathrm{NN}}}=200$ GeV. The $v_0(p_{\rm T})$ results are compared with STAR preliminary data~\cite{MondalDAE2026}. Lower panels: Ratio of Case I to Case II.}
  \label{fig:fixed}
\end{figure*}

\begin{figure*}[!htbp]
\centering
  \includegraphics[scale=0.65]{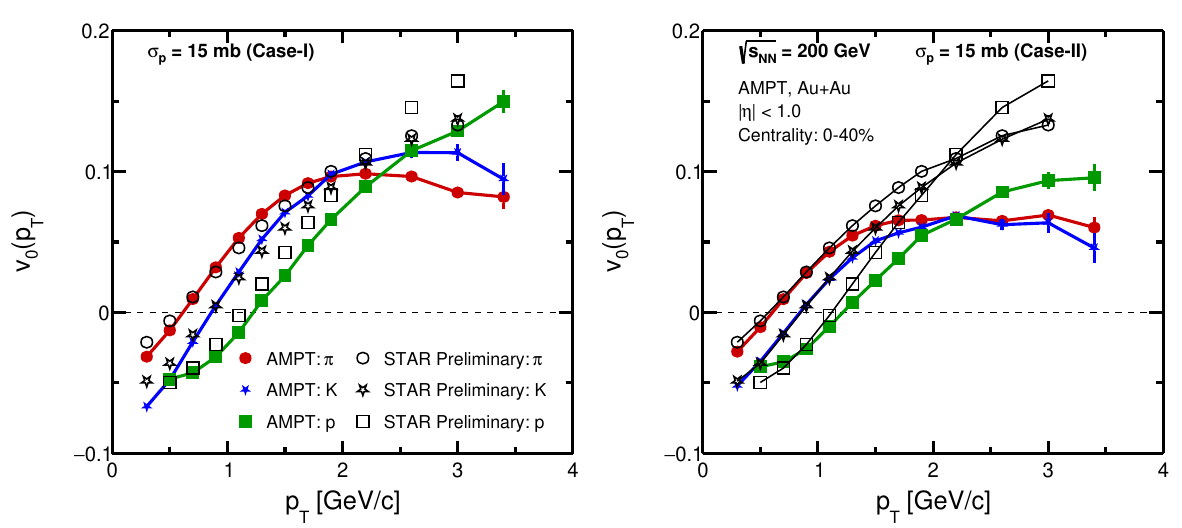}
  \caption{$v_0(p_{\rm T})$ of pions, kaons, and protons from AMPT-SM compared with STAR preliminary data~\cite{Wang:2026tvi,WangSQM2026, MondalDAE2026} in 0–40\% Au+Au collisions at $\sqrt{s_{\mathrm{NN}}}=200$ GeV for Case I (left) and Case II (right), both with $\sigma_p = 15$ mb.}  
  \label{fig:species}
\end{figure*}

 \subsection{Dependence on the total partonic cross section}
 
The next question is whether the magnitude of the total partonic cross section influences the observed response. Figure~\ref{fig:sigmas} compares the results for $\sigma_p=3$, 10, and 15 mb with STAR charged-hadron measurements. In 0--40\% centrality, the 3 mb curve rises more slowly with $p_{\rm T}$ and lies below the measured values at intermediate and high $p_{\rm T}$. The 10 and 15 mb calculations show a stronger increase with increasing $p_{T}$ and move closer to the STAR data trend, with the 15 mb curve generally higher over the upper part of the plotted $p_{T}$ range. This provides a phenomenological demonstration that the final-state differential fluctuation response is sensitive to the strength of partonic rescattering in the model. The peripheral panel provides an equally important qualification. In 70--80\% centrality the three model curves are much closer to one another, while the STAR data rise considerably more steeply at higher $p_{\rm T}$. The model therefore does not provide a uniformly successful description across centralities merely by increasing the total partonic cross section. Rather, the comparison reveals a centrality-dependent response and highlights a region where additional physics or model limitations may play a role. We therefore use 15 mb as a useful phenomenological configuration for the subsequent controlled comparison, rather than interpreting it as an experimentally determined value of the partonic cross section.

\subsection{The comparison at fixed total cross section}

We now return to the question that motivates the study. Figure~\ref{fig:fixed} compares Case I and Case II, which have the same nominal total cross section of $\sigma_{\rm tot}=15$ mb but different angular scattering configurations. In the right panel, their charged-hadron $v_0(p_{\rm T})$ curves are similar at low transverse momentum but separate progressively toward higher $p_{\rm T}$. Case I, characterized by less forward-peaked scattering and a larger transport cross section at fixed parton-pair energy, produces a stronger differential response than Case II and lies closer to the STAR measurements as $p_T$ increases. The lower panel shows the ratio of the Case I to Case II results, highlighting their relative difference, which reaches a maximum of approximately 50\% over the displayed $p_{\rm T}$ range. This ordering is consistent with the transport-weighted angular comparison in Fig.~\ref{fig:transport}. It is this result---rather than the general increase of $v_0(p_T)$ with total cross section---that demonstrates why the total cross section alone is an incomplete specification of the model's microscopic dynamics. The left panel shows nearly overlapping single-particle transverse-momentum spectra for the two parameter sets in the same 0--40\% centrality class. This contrast between the average spectra and their event-by-event fluctuations is the central observation of the present work. It demonstrates that, within the same event class, scattering configurations producing similar average transverse momentum distributions can nevertheless generate different correlations between particle production at a given $p_{\rm T}$ and event-wise mean transverse momentum. The differential fluctuation observable therefore retains sensitivity to aspects of the microscopic scattering dynamics that are not readily distinguishable through the average spectra alone. Within AMPT, these findings establish that the nominal total partonic cross section is insufficient to characterize the $v_0(p_{\rm T})$ response and highlight the relevance of the scattering angular distribution and its associated momentum-transport properties. The calculation does not uniquely isolate a QGP viscosity or prove that the entire difference is produced directly by individual partonic scatterings; the collision histories, coalescence, and event-by-event fluctuations also respond to changes in the scattering parameters. These effects are part of the model evolution through which the microscopic difference becomes observable.

\subsection{Identified hadrons and the radial-flow interpretation}

The identified-hadron results provide a further test of the sensitivity of $v_0(p_{\rm T})$ to partonic scattering dynamics. Figure~\ref{fig:species} compares pion, kaon, and proton $v_0(p_{\rm T})$ for Case I (left) and Case II (right) with STAR measurements in 0--40\% centrality. The model exhibits distinct species-dependent curves. Relative to the Case II configuration, the Case I calculation reproduces parts of the experimentally observed trends more closely, particularly for protons at higher $p_{\rm T}$. The pion and kaon $v_0(p_{\rm T})$ from AMPT tend to flatten or decrease at higher $p_{\rm T}$, more prominently in Case II than in Case I, whereas the STAR measurements continue to increase. For protons, Case I shows a stronger increase with $p_{\rm T}$ and approaches the STAR trend more closely than Case II. These comparisons indicate that the sensitivity to the scattering configuration extends beyond inclusive charged hadrons shown in Figure~\ref{fig:fixed}, although the quantitative description remains species dependent.

\section{Summary and Conclusions}

In this work, we have investigated the sensitivity of $p_\mathrm{T}$-differential radial-flow fluctuations to partonic scattering dynamics in Au+Au collisions at $(\sqrt{s_{NN}}=200)$ GeV using the string-melting version of AMPT. The results show that the final-state $v_0(p_{\mathrm{T}})$ is strongly influenced by varying partonic interaction strength, while variations in the hadronic cascade have a comparatively smaller effect under the investigated conditions. Increasing the nominal total partonic scattering cross section ($\sigma_p$) from 3 to 15 mb enhances the $v_0(p_{\mathrm{T}})$ response in 0--40\% centrality and improves the description of the STAR measurements, although the peripheral data remain substantially underestimated. 

The key finding is that two partonic scattering configurations, with identical nominal total cross section ($\sigma_{\mathrm{p}}= 15$ mb) but different angular distributions of parton--parton scatterings, produce very similar average $p_{T}$-spectra while generating very different $v_0(p_{\mathrm{T}})$ responses. The configuration with less forward-peaked scattering and a larger momentum transport cross section ($\sigma_{\mathrm{tr}}$) at fixed parton-pair energy exhibits the stronger differential response. This demonstrates that the total partonic cross section alone does not fully characterize the response of $p_{T}$-differential radial-flow fluctuations within AMPT. The observed sensitivity, together with the identified-hadron results, suggests that $v_0(p_{\mathrm{T}})$ can provide complementary information on partonic scattering dynamics beyond that contained in average particle spectra. These findings motivate the use of differential radial-flow fluctuations alongside established collective observables to further constrain the microscopic transport properties of strongly interacting matter.

\section{Acknowledgements}

This work is supported by the Department of Atomic Energy (DAE), Government of India. The authors acknowledge the use of the Kanaad HPC and computational facility at the School of Physical Sciences, National Institute of Science Education and Research (NISER), Bhubaneswar. B.~Mohanty acknowledges support from the ANRF J.~C. Bose Fellowship. The authors acknowledge the use of AI-based tools, ChatGPT and Claude, for language refinement to improve the readability of the manuscript. All revisions were reviewed to preserve the intended meaning and scientific content.

\bibliographystyle{apsrev4-1} 
\bibliography{ReferencesC6_list} 

@article{STAR:2005gfr,
    author = "Adams, John and others",
    collaboration = "STAR",
    title = "{Experimental and theoretical challenges in the search for the quark gluon plasma: The STAR Collaboration's critical assessment of the evidence from RHIC collisions}",
    eprint = "nucl-ex/0501009",
    archivePrefix = "arXiv",
    doi = "10.1016/j.nuclphysa.2005.03.085",
    journal = "Nucl. Phys. A",
    volume = "757",
    pages = "102--183",
    year = "2005"
}

@article{PHENIX:2004vcz,
    author = "Adcox, K. and others",
    collaboration = "PHENIX",
    title = "{Formation of dense partonic matter in relativistic nucleus-nucleus collisions at RHIC: Experimental evaluation by the PHENIX collaboration}",
    eprint = "nucl-ex/0410003",
    archivePrefix = "arXiv",
    doi = "10.1016/j.nuclphysa.2005.03.086",
    journal = "Nucl. Phys. A",
    volume = "757",
    pages = "184--283",
    year = "2005"
}

@article{BRAHMS:2004adc,
    author = "Arsene, I. and others",
    collaboration = "BRAHMS",
    title = "{Quark gluon plasma and color glass condensate at RHIC? The Perspective from the BRAHMS experiment}",
    eprint = "nucl-ex/0410020",
    archivePrefix = "arXiv",
    doi = "10.1016/j.nuclphysa.2005.02.130",
    journal = "Nucl. Phys. A",
    volume = "757",
    pages = "1--27",
    year = "2005"
}

@article{PHOBOS:2004zne,
    author = "Back, B. B. and others",
    collaboration = "PHOBOS",
    title = "{The PHOBOS perspective on discoveries at RHIC}",
    eprint = "nucl-ex/0410022",
    archivePrefix = "arXiv",
    doi = "10.1016/j.nuclphysa.2005.03.084",
    journal = "Nucl. Phys. A",
    volume = "757",
    pages = "28--101",
    year = "2005"
}

@article{Shuryak:1978ij,
    author = "Shuryak, Edward V.",
    title = "{Quark-Gluon Plasma and Hadronic Production of Leptons, Photons and Psions}",
    reportNumber = "IYF-78-24",
    doi = "10.1016/0370-2693(78)90370-2",
    journal = "Phys. Lett. B",
    volume = "78",
    pages = "150",
    year = "1978"
}

@article{Cleymans:1985wb,
    author = "Cleymans, J. and Gavai, R. V. and Suhonen, E.",
    title = "{Quarks and Gluons at High Temperatures and Densities}",
    reportNumber = "BI-TP-85-05",
    doi = "10.1016/0370-1573(86)90169-9",
    journal = "Phys. Rept.",
    volume = "130",
    pages = "217",
    year = "1986"
}

@article{ALICE:2014sbx,
    author = "Abelev, Betty Bezverkhny and others",
    collaboration = "ALICE",
    title = "{Performance of the ALICE Experiment at the CERN LHC}",
    eprint = "1402.4476",
    archivePrefix = "arXiv",
    primaryClass = "nucl-ex",
    reportNumber = "CERN-PH-EP-2014-031",
    doi = "10.1142/S0217751X14300440",
    journal = "Int. J. Mod. Phys. A",
    volume = "29",
    pages = "1430044",
    year = "2014"
}

@article{Ollitrault:2007du,
    author = "Ollitrault, Jean-Yves",
    title = "{Relativistic hydrodynamics for heavy-ion collisions}",
    eprint = "0708.2433",
    archivePrefix = "arXiv",
    primaryClass = "nucl-th",
    doi = "10.1088/0143-0807/29/2/010",
    journal = "Eur. J. Phys.",
    volume = "29",
    pages = "275--302",
    year = "2008"
}

@article{Voloshin:1994mz,
    author = "Voloshin, S. and Zhang, Y.",
    title = "{Flow study in relativistic nuclear collisions by Fourier expansion of Azimuthal particle distributions}",
    eprint = "hep-ph/9407282",
    archivePrefix = "arXiv",
    doi = "10.1007/s002880050141",
    journal = "Z. Phys. C",
    volume = "70",
    pages = "665--672",
    year = "1996"
}

@article{Poskanzer:1998yz,
    author = "Poskanzer, Arthur M. and Voloshin, S. A.",
    title = "{Methods for analyzing anisotropic flow in relativistic nuclear collisions}",
    eprint = "nucl-ex/9805001",
    archivePrefix = "arXiv",
    doi = "10.1103/PhysRevC.58.1671",
    journal = "Phys. Rev. C",
    volume = "58",
    pages = "1671--1678",
    year = "1998"
}

@article{Teaney:2000cw,
    author = "Teaney, D. and Lauret, J. and Shuryak, Edward V.",
    title = "{Flow at the SPS and RHIC as a quark gluon plasma signature}",
    eprint = "nucl-th/0011058",
    archivePrefix = "arXiv",
    doi = "10.1103/PhysRevLett.86.4783",
    journal = "Phys. Rev. Lett.",
    volume = "86",
    pages = "4783--4786",
    year = "2001"
}

@article{Qin:2010pf,
    author = "Qin, Guang-You and Petersen, Hannah and Bass, Steffen A. and Muller, Berndt",
    title = "{Translation of collision geometry fluctuations into momentum anisotropies in relativistic heavy-ion collisions}",
    eprint = "1009.1847",
    archivePrefix = "arXiv",
    primaryClass = "nucl-th",
    doi = "10.1103/PhysRevC.82.064903",
    journal = "Phys. Rev. C",
    volume = "82",
    pages = "064903",
    year = "2010"
}

@article{Schnedermann:1993ws,
    author = "Schnedermann, Ekkard and Sollfrank, Josef and Heinz, Ulrich W.",
    title = "{Thermal phenomenology of hadrons from 200-A/GeV S+S collisions}",
    eprint = "nucl-th/9307020",
    archivePrefix = "arXiv",
    reportNumber = "TPR-93-16",
    doi = "10.1103/PhysRevC.48.2462",
    journal = "Phys. Rev. C",
    volume = "48",
    pages = "2462--2475",
    year = "1993"
}

@article{STAR:2017sal,
    author = "Adamczyk, L. and others",
    collaboration = "STAR",
    title = "{Bulk Properties of the Medium Produced in Relativistic Heavy-Ion Collisions from the Beam Energy Scan Program}",
    eprint = "1701.07065",
    archivePrefix = "arXiv",
    primaryClass = "nucl-ex",
    doi = "10.1103/PhysRevC.96.044904",
    journal = "Phys. Rev. C",
    volume = "96",
    number = "4",
    pages = "044904",
    year = "2017"
}

@article{ALICE:2019hno,
    author = "Acharya, Shreyasi and others",
    collaboration = "ALICE",
    title = "{Production of charged pions, kaons, and (anti-)protons in Pb-Pb and inelastic $pp$ collisions at $\sqrt {s_{NN}}$ = 5.02 TeV}",
    eprint = "1910.07678",
    archivePrefix = "arXiv",
    primaryClass = "nucl-ex",
    reportNumber = "CERN-EP-2019-208",
    doi = "10.1103/PhysRevC.101.044907",
    journal = "Phys. Rev. C",
    volume = "101",
    number = "4",
    pages = "044907",
    year = "2020"
}

@article{Schenke:2020uqq,
    author = {Schenke, Bj{\"o}rn and Shen, Chun and Teaney, Derek},
    title = "{Transverse momentum fluctuations and their correlation with elliptic flow in nuclear collision}",
    eprint = "2004.00690",
    archivePrefix = "arXiv",
    primaryClass = "nucl-th",
    doi = "10.1103/PhysRevC.102.034905",
    journal = "Phys. Rev. C",
    volume = "102",
    number = "3",
    pages = "034905",
    year = "2020"
}

@article{Parida:2024ckk,
    author = "Parida, Tribhuban and Samanta, Rupam and Ollitrault, Jean-Yves",
    title = "{Probing collectivity in heavy-ion collisions with fluctuations of the pT spectrum}",
    eprint = "2407.17313",
    archivePrefix = "arXiv",
    primaryClass = "nucl-th",
    doi = "10.1016/j.physletb.2024.138985",
    journal = "Phys. Lett. B",
    volume = "857",
    pages = "138985",
    year = "2024"
}

@article{Saha:2025nyu,
    author = "Saha, Swati and Singh, Ranbir and Mohanty, Bedangadas",
    title = "{pT-differential radial flow in a blast-wave model}",
    eprint = "2505.19697",
    archivePrefix = "arXiv",
    primaryClass = "nucl-ex",
    doi = "10.1103/83zq-kdjg",
    journal = "Phys. Rev. C",
    volume = "112",
    number = "2",
    pages = "024902",
    year = "2025"
}

@article{ALICE:2025iud,
    author = "Acharya, Shreyasi and others",
    collaboration = "ALICE",
    title = "{Long-range transverse momentum correlations and radial flow in Pb$-$Pb collisions at the LHC}",
    eprint = "2504.04796",
    archivePrefix = "arXiv",
    primaryClass = "nucl-ex",
    reportNumber = "CERN-EP-2025-084",
    doi = "10.1103/l36g-6f46",
    journal = "Phys. Rev. Lett.",
    volume = "136",
    number = "3",
    pages = "032302",
    year = "2026"
}

@article{ATLAS:2025ztg,
    author = "Aad, Georges and others",
    collaboration = "ATLAS",
    title = "{Evidence for the Collective Nature of Radial Flow in Pb+Pb Collisions with the ATLAS Detector}",
    eprint = "2503.24125",
    archivePrefix = "arXiv",
    primaryClass = "nucl-ex",
    reportNumber = "CERN-EP-2025-068",
    doi = "10.1103/ldcn-r2lq",
    journal = "Phys. Rev. Lett.",
    volume = "136",
    number = "3",
    pages = "032301",
    year = "2026"
}

@article{Wang:2026tvi,
    author = "Wang, Zaining",
    collaboration = "STAR",
    title = "{Collision energy and system size dependence of pT-differential radial flow fluctuations v0(pT) at RHIC}",
    eprint = "2608.00190",
    archivePrefix = "arXiv",
    primaryClass = "nucl-ex",
    doi = "10.1016/j.jspc.2026.100515",
    journal = "J. Subatomic Part. Cosmol.",
    volume = "6",
    pages = "100515",
    year = "2026"
}

@misc{WangSQM2026,
    author       = "Wang, Zaining",
    collaboration = "STAR",
    title        = "{Collision Energy and System Size Dependent Radial Flow Fluctuations at RHIC}",
    howpublished = "Talk presented at the 22nd International Conference on Strangeness in Quark Matter (SQM 2026)",
    year         = "2026",
    url          = "https://indico.global/event/13943/contributions/143394/attachments/68141/132123/sQM_v0pt200GeV_Zaining.pdf"
}

@misc{MondalDAE2026,
    author       = "Mondal, Bappaditya",
    collaboration = "STAR",
    title        = "{Probing Radial Flow and Its Fluctuations using $v_0(p_T)$ in Au+Au collisions at RHIC}",
    howpublished = "Talk presented at the DAE-BRNS High Energy Physics (DAE-BRNS-HEP) Symposium (DAE-HEP 2026), IIT Hyderabad",
    year         = "2026",
    url          = "https://indico.global/event/18666/contributions/171095/attachments/80975/158486/DAE_HEP_2026_IITH_d5.pdf"
}

@article{Lin:2001zk,
    author = "Lin, Zi-wei and Ko, C. M.",
    title = "{Partonic effects on the elliptic flow at RHIC}",
    eprint = "nucl-th/0108039",
    archivePrefix = "arXiv",
    doi = "10.1103/PhysRevC.65.034904",
    journal = "Phys. Rev. C",
    volume = "65",
    pages = "034904",
    year = "2002"
}

@article{Lin:2004en,
    author = "Lin, Zi-Wei and Ko, Che Ming and Li, Bao-An and Zhang, Bin and Pal, Subrata",
    title = "{A Multi-phase transport model for relativistic heavy ion collisions}",
    eprint = "nucl-th/0411110",
    archivePrefix = "arXiv",
    doi = "10.1103/PhysRevC.72.064901",
    journal = "Phys. Rev. C",
    volume = "72",
    pages = "064901",
    year = "2005"
}

@article{Gyulassy:1994ew,
    author = "Gyulassy, Miklos and Wang, Xin-Nian",
    title = "{HIJING 1.0: A Monte Carlo program for parton and particle production in high-energy hadronic and nuclear collisions}",
    eprint = "nucl-th/9502021",
    archivePrefix = "arXiv",
    reportNumber = "LBL-34246",
    doi = "10.1016/0010-4655(94)90057-4",
    journal = "Comput. Phys. Commun.",
    volume = "83",
    pages = "307",
    year = "1994"
}

@article{Greco:2003xt,
    author = "Greco, V. and Ko, C. M. and Levai, P.",
    title = "{Parton coalescence and anti-proton / pion anomaly at RHIC}",
    eprint = "nucl-th/0301093",
    archivePrefix = "arXiv",
    doi = "10.1103/PhysRevLett.90.202302",
    journal = "Phys. Rev. Lett.",
    volume = "90",
    pages = "202302",
    year = "2003"
}

@article{Fries:2003vb,
    author = "Fries, R. J. and Muller, Berndt and Nonaka, C. and Bass, S. A.",
    title = "{Hadronization in heavy ion collisions: Recombination and fragmentation of partons}",
    eprint = "nucl-th/0301087",
    archivePrefix = "arXiv",
    reportNumber = "DUKE-TH-03-233",
    doi = "10.1103/PhysRevLett.90.202303",
    journal = "Phys. Rev. Lett.",
    volume = "90",
    pages = "202303",
    year = "2003"
}

@article{Fries:2003kq,
    author = "Fries, R. J. and Muller, Berndt and Nonaka, C. and Bass, S. A.",
    title = "{Hadron production in heavy ion collisions: Fragmentation and recombination from a dense parton phase}",
    eprint = "nucl-th/0306027",
    archivePrefix = "arXiv",
    doi = "10.1103/PhysRevC.68.044902",
    journal = "Phys. Rev. C",
    volume = "68",
    pages = "044902",
    year = "2003"
}

@article{Du:2025dpu,
    author = "Du, Lipei",
    title = "{Characterizing radial flow fluctuations in relativistic heavy-ion collisions at top RHIC and LHC energies}",
    eprint = "2508.07184",
    archivePrefix = "arXiv",
    primaryClass = "nucl-ex",
    doi = "10.1103/9pvq-ph1c",
    journal = "Phys. Rev. C",
    volume = "113",
    number = "1",
    pages = "014901",
    year = "2026"
}

@article{Jia:2025rab,
    author = "Jia, Jiangyong",
    title = "{Sources of Radial-Flow Fluctuations in the Quark-Gluon Plasma}",
    eprint = "2507.14399",
    archivePrefix = "arXiv",
    primaryClass = "nucl-th",
    doi = "10.1103/d6mc-sq8m",
    journal = "Phys. Rev. Lett.",
    volume = "136",
    number = "11",
    pages = "112301",
    year = "2026"
}

@article{Wan:2025rzg,
    author = "Wan, Jie and Wang, Chun-Zheng and Shou, Qi-Ye and Ma, Yu-Gang",
    title = "{Tracing pT-differential radial flow from blast-wave analytics to quark coalescence}",
    eprint = "2509.24889",
    archivePrefix = "arXiv",
    primaryClass = "nucl-th",
    doi = "10.1103/hk6w-hx6h",
    journal = "Phys. Rev. C",
    volume = "113",
    number = "6",
    pages = "064902",
    year = "2026"
}

@article{MacKay:2022uxo,
    author = "MacKay, Noah M. and Lin, Zi-Wei",
    title = "{The shear viscosity of parton matter under anisotropic scatterings}",
    eprint = "2208.06027",
    archivePrefix = "arXiv",
    primaryClass = "nucl-th",
    doi = "10.1140/epjc/s10052-022-10892-y",
    journal = "Eur. Phys. J. C",
    volume = "82",
    number = "10",
    pages = "918",
    year = "2022"
}

\end{document}